\documentclass[]{jfm}
\usepackage{graphicx}
\usepackage{newtxtext}
\usepackage{newtxmath}
\usepackage{natbib}
\usepackage{hyperref}
\usepackage{dcolumn}
\usepackage{bm}
\usepackage{gensymb}
\usepackage{tabularx}
\usepackage{color}
\usepackage{braket}
\usepackage{comment}
\hypersetup{colorlinks=true,urlcolor=blue,citecolor=blue}
 
\title{Longitudinal burst patterns in inclined thermal convection}
\shorttitle{Longitudinal burst patterns in inclined thermal convection}
\shortauthor{Z. Zheng, L.S. Tuckerman and T.M. Schneider}

\author{Zheng Zheng\aff{1,2}\corresp{\email{zheng.zheng@seu.edu.cn}}, 
        Laurette S. Tuckerman\aff{3} 
        \and Tobias M. Schneider\aff{2}}

\affiliation{
\aff{1} School of Mechanical Engineering, Southeast University, 211189 Nanjing, China
\aff{2} Emergent Complexity in Physical Systems Laboratory (ECPS), \'Ecole Polytechnique F\'ed\'erale de Lausanne, CH 1015 Lausanne, Switzerland
\aff{3} Physique et M\'ecanique des Milieux H\'et\'erog\`enes (PMMH), CNRS, ESPCI Paris, PSL University, Sorbonne Universit\'e, Universit\'e de Paris, 75005 Paris, France}

\begin{document}
\maketitle

\begin{abstract}
Thermal convection in a confined fluid layer inclined against gravity exhibits a large variety of self-organized flow patterns including bursting spots. We numerically investigate a parameter regime above the onset of linear instability, at Rayleigh number $Ra\approx11000$, Prandtl number $Pr=1.07$ and inclination angle $\gamma=100\degree$. At these control parameters, the longitudinal burst pattern emerges and decays periodically within a background of transverse oscillatory rolls---also called switching diamond panes. We construct invariant solutions (equilibria and periodic orbits) of the three-dimensional Oberbeck--Boussinesq equations underlying the intricate bursting pattern, and identify a long periodic orbit capturing the core structure of longitudinal bursts. This long periodic orbit approaches a heteroclinic cycle close to the global bifurcation point, and is shown to quantitatively describe averaged global quantities of the weakly turbulent flow in this range of control parameters. From a dynamical-systems point of view, this heteroclinic cycle emerges from two symmetrically-related equilibria which result from a tertiary bifurcation. A symmetry-breaking eigenvector of the equilibria that initiates the heteroclinic orbit is shown to explain the bursting behaviour. Taken together, these results highlight the power of non-linear dynamical systems approach for understanding the bifurcation-theoretic origin of exotic convection patterns observed in high-dimensional, spatio-temporally chaotic fluid mechanical systems.
\end{abstract}


\section{Introduction}
\par Inclined layer convection (ILC), sometimes termed inclined thermal convection in this work, refers to the buoyancy- and shear-driven flow in a wall-bounded fluid layer inclined against gravity. This system exhibits a rich array of flow patterns and instabilities that differ markedly from the classical Rayleigh--B\'enard convection, due to the combined effect of buoyancy and shear. The dynamics of ILC is governed by three control parameters: Rayleigh number ($Ra$), Prandtl number ($Pr$), and inclination angle ($\gamma$) which modulates the relative contributions of buoyancy- and shear-driven mechanisms. Variations in these control parameters lead to a diverse range of flow behaviours, including steady convection rolls, travelling waves, time-periodic oscillations, and spatio-temporal chaos \citep{Daniels2000, Subramanian2016, Reetz2020a, Reetz2020b, Zheng2026SDP}.

\par Inclined thermal convection is particularly valuable as a model system in fluid dynamics due to its experimental accessibility---achievable with simple fluid layers such as air, compressed CO$_2$, silicone oil, and water in precisely controlled setups \citep{Hart1971a, Hart1971b, Daniels2000}---and its unambiguous, deterministic governing Oberbeck--Boussinesq (or essentially Navier--Stokes) equations. These ingredients make ILC an ideal system for studying pattern formation, flow instability and transition, as well as for quantitatively comparing the results with (linear and non-linear) theories and numerical simulations \citep{vest1969stability, fujimura1993mixed, Clever1995}. Moreover, the ILC system has practical relevance to many geophysical and industrial processes, such as mantle convection and inclined film cooling, where inclined thermal gradients are common.

\par
\begin{figure}
    \centering
    \captionsetup{font={footnotesize}}
    \captionsetup{width=13.5cm}
    \captionsetup{format=plain, justification=justified}
    \includegraphics[width=0.3\columnwidth]{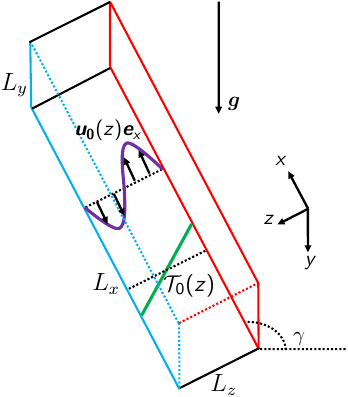}
    \caption{\label{ILC_figure} Schematic of the inclined layer convection cell where the confined fluid layer is inclined against the gravity by $\gamma=100\degree$. The fluid is heated from above. The co-ordinates $x$, $y$ and $z$ represent the streamwise, spanwise and wall-normal directions, respectively. The flow is bounded between two walls in $z$ direction at $z=\pm0.5$. The velocity and temperature profile of the laminar base solution are shown as the purple curve and the green line.}
\end{figure}

 Unlike pure shear flows such as plane Couette flow whose base state remains theoretically linearly stable for all Reynolds numbers, convection systems admit linear instability. The base flow in ILC loses linear stability at a critical Rayleigh number which is a function of $\gamma$, $Pr$, and computational domain size (wavelength). Beyond the threshold, the primary state bifurcates to two different types of secondary states depending on $\gamma$. At $Pr=1.07$ (compressed CO$_2$), the minimum periodic domain supporting the instability is $[L_x, L_y, L_z] = [2.2211, 2.0162, 1]$; see figure \ref{ILC_figure}, \citet{Reetz2020a} and \citet{Reetz2020b}. For small angles up to $\gamma$$\sim$$77.8\degree$, the primary instability is buoyancy driven and the resulting secondary state is longitudinal rolls; for angles higher than $\gamma$$\sim$$77.8\degree$, the primary instability is shear driven and the resulting secondary state is transverse rolls. We only focus on the shear dominant regime at $\gamma=100\degree$ in this work.

\par \citet{Daniels2000} performed experiments on ILC at $Pr=1.07$ in the weakly non-linear regime and explored the flow dynamics as a function of $Ra$ and $\gamma$. In the parameter range relevant for this work ($\gamma=100\degree$), they showed experimental results, including photographs, at $Ra\approx10000$ and $Ra\approx11000$ (10\% and 19\% above threshold, respectively). At a Rayleigh number 10\% above threshold, \citet{Daniels2000} report switching diamond panes (SDP) patterns, consisting of chaotic switching transverse convection rolls forming diamond-shaped amplitude modulations. According to the experiments, the SDP pattern is unstable to longitudinal bursts (LB) at Rayleigh numbers above this. The LB pattern contains multiple bursting spots at many different locations in a spatially extended domain; they travel and drift in the streamwise direction within an SDP-pattern background. The complete pattern name ``longitudinal bursts within diamond panes'' given by \citet{Daniels2000} thus comes from these experimental observations. For the sake of simplicity, we will often use ``longitudinal bursts'' or ``LB'' to refer to the ``longitudinal bursts within diamond panes'' pattern. Note, however, that at slightly lower inclination angles $\gamma\approx80\degree$, \citet{Daniels2000} also report a different pattern of longitudinal bursts; the pattern structure there is much less chaotic than the one we describe here and is localized in space. We do not study this localized LB pattern in this work.

\par Numerically, a rich variety of spatio-temporal patterns in ILC at $Pr=1.07$ have been studied by \citet{Subramanian2016} by weakly non-linear methods, and by \citet{Reetz2020a, Reetz2020b} and \citet{Zheng2026SDP}, who carried out three-dimensional (3D) direct numerical simulations (DNS) and numerical bifurcation analysis based on invariant solutions (mostly fixed points, travelling waves, and periodic orbits). These invariant solutions are mostly computed by starting from initial guesses extracted from DNS data. They capture structures observed in flow simulations and experiments, form the building blocks of the weakly turbulent dynamics, and may enable a quantitative description of transitional turbulence using periodic orbit theory \citep{Kawahara2012, Chandler2013, Graham2021, Page2024, Zheng2025part3}. In the shear dominant regime, \citet{Zheng2026SDP} has studied the bifurcation structure from transverse rolls to switching diamond panes at $\gamma=100\degree$. At higher Rayleigh numbers at $\gamma=100\degree$ however, the LB pattern has not been explored. When describing the LB pattern, \citet{Subramanian2016, Reetz2020b} and \citet{Zheng2026SDP} all emphasize the complexity involved in the pattern structure and the difficulty on understanding its mechanism. These open questions have motivated the present work.

\par We briefly review various numerical and theoretical investigations of bursting phenomena. A robust mechanism generating regular or irregular bursts in binary fluid convection due to interactions between oscillatory modes of odd and even parity in large but finite aspect ratio systems is discussed in \citet{Moehlis1998forced}. \citet{Busse2000bursts} studied bursts of chaotic convection associated with the instability of longitudinal rolls at $\gamma\approx 20\degree$ and $Pr=0.71$. Bursting dynamics involved in a heteroclinic cycle in low-Prandtl-number rotating convection was investigated by \citet{Dawes2001}, who constructed the normal form of the bifurcation problem. Intermittent and localized transverse bursts in inclined thermal convection were studied by \citet{Daniels2003}, focusing on the duration of bursting intervals. \citet{Madruga2006} reported localized chaotic bursting in non-Boussinesq rotating convection. Localized bursting events in binary-mixture convection in large-aspect-ratio annular containers were studied by \citet{Alonso2007}. Bursting dynamics involving the creation of a relative periodic orbit of infinite period and length due to a homoclinic cascade in Taylor--Couette flow was discussed by \citet{Abshagen2008}. Dynamical indicators for the prediction of bursting phenomena (or rare extreme events) in two-dimensional Kolmogorov flow are explored in \citet{Farazmand2016}.

\par To increase our understanding of the observed longitudinal bursts in inclined thermal convection, we aim at constructing (unstable) periodic orbits underlying the bursting dynamics, and investigate their bifurcation-theoretic origins. The rest of the manuscript is structured as follows. In \S \ref{sec:methods}, we briefly present the numerical methods and concepts used in our research. The DNS results from large domain simulations, the converged periodic orbit in a small domain, its bifurcation structure, and other relevant invariant states identified via parametric continuations will be discussed in \S \ref{sec:results}. In \S \ref{sec:statistics}, a statistical description of the chaotic dynamics based on one converged periodic orbit is shown. Concluding remarks and future research directions will be outlined in \S \ref{sec:conclusion}.

\section{Inclined layer convection system and numerical methods}
\label{sec:methods}
\par We refer readers to \citet{Reetz2019thesis, Reetz2020a, Reetz2020b} as well as \citet{Zheng2024part1, Zheng2024part2, Zheng2025PhD} for more detailed descriptions of the numerical concepts used in this research. Here, we will only summarize the key points. The direct numerical simulations (DNS) are performed with the ILC extension module of the pseudo-spectral code \textit{Channelflow 2.0} \citep{Gibson2019}. The governing non-linear Oberbeck--Boussinesq equations of our convection system are 
\begin{align}
    \dfrac{\partial \boldsymbol u}{\partial t}+ (\boldsymbol u \cdot \nabla)\boldsymbol u &= -\nabla p + \left(\frac{Pr}{Ra}\right)^{1/2} \nabla^2 \boldsymbol u - \hat{\boldsymbol{g}}\mathcal{T}, \label{appa} \\
    \dfrac{\partial \mathcal{T}}{\partial t} + (\boldsymbol u \cdot \nabla)\mathcal{T} &= \left(\frac{1}{Pr\: Ra}\right)^{1/2} \nabla^2 \mathcal{T}, \label{appb} \\
    \nabla \cdot  \boldsymbol u&= 0, \label{appc} 
\end{align}
where $\boldsymbol u$, $p$, $\mathcal{T}$ stand for total velocity, pressure and temperature fields respectively. The computational domain, depicted in figure \ref{ILC_figure}, is bounded in the wall-normal direction at $z=\pm 0.5$ where $\boldsymbol u(z=\pm0.5)=0$ and $\mathcal{T}(z=\pm0.5)=\mp0.5$, and is inclined against gravity by $\gamma$: $\hat{\boldsymbol{g}}= -\sin(\gamma)\boldsymbol e_x - \cos(\gamma)\boldsymbol e_z$. The system admits a laminar base solution, illustrated in figure \ref{ILC_figure}, depending only on the wall-normal coordinate $z$: 
\begin{align}
    \boldsymbol u_0(z) &= \dfrac {\sin(\gamma)\sqrt{Ra}}{6\sqrt{Pr}} \left( z^3 - \frac{1}{4}z \right) \boldsymbol e_x, \label{laminara} \\
    \mathcal{T}_0(z) &= -z,  \label{laminarb} \\
    p_0(z) &= \Pi - \cos(\gamma)z^2/2, \label{laminarc} 
\end{align}
with arbitrary pressure constant $\Pi$. We fix $Pr=1.07$, $\gamma=100\degree$, and vary the Rayleigh number in this work.

\par We use several computational domains in this work. Keeping $L_z=1$, the smallest domain, of size $[L_x, L_y, L_z] = [12, 6, 1]$, is discretized by $[N_x, N_y, N_z] = [96, 48, 31]$ Fourier--Fourier--Chebychev collocation points. The grid for larger domains---$[L_x, L_y, L_z] = [24, 12, 1]$, $[48, 24, 1]$, and $[96, 48, 1]$---scales accordingly. The ILC system is equivariant under translation symmetry in the $x$ and $y$ directions \eqref{sym_a}, reflection symmetry with respect to $y$ \eqref{sym_b}, and combined reflection in $x$ and $z$ \eqref{sym_c}:
\begin{subequations}
\begin{eqnarray}
    \pi_y[U,V,W,\mathcal{T}](x,y,z) &\equiv& [U,-V,W,\mathcal{T}](x, -y,z), \label{sym_b}\\
    \pi_{xz}[U,V,W,\mathcal{T}](x,y,z) &\equiv& [-U,V,-W,-\mathcal{T}](-x, y,-z), \label{sym_c} \\
    \tau(\Delta x, \Delta y)[U,V,W,\mathcal{T}](x,y,z) &\equiv& [U,V,W,\mathcal{T}](x+\Delta x, y + \Delta y,z). \label{sym_a}
\end{eqnarray}
\end{subequations}
These operations generate the group $S \equiv \braket{\pi_y, \pi_{xz}, \tau(\Delta y, \Delta z)} \sim [O(2)]_y \times [O(2)]_{x,z}$. We will specify the symmetries of each invariant solution in the following. 

\par Invariant solutions are state vectors $\boldsymbol{x}^{*}(t)$ satisfying the recurrent equation
\begin{equation}
    \mathcal{G}(\boldsymbol{x}^{*})=\sigma \mathcal{F}^T(\boldsymbol{x}^{*}) - \boldsymbol{x}^{*} = 0,
    \label{invariant_equation}   
\end{equation}
where $\sigma$ is a symmetry operator and $\mathcal{F}^T$ is the evolution operator integrating \eqref{appa}--\eqref{appc} from an initial state $\boldsymbol{x}^{*}$ over a finite time period $T$. We adopt the shooting-based Newton method to converge invariant solutions; the convergence is considered to be reached once the residual of \eqref{invariant_equation} is sufficiently small ($\mathcal{G}(\boldsymbol{x}^{*})<10^{-11}$). The multi-shooting method \citep{Sanchez2010} is used to converge periodic orbits with long periods that are close to a global bifurcation point. Recurrent flow analysis is employed to construct initial guesses; time-dependent simulations locate states at which nearly-periodic solutions or near recurrences are detected, and these states are used as initial conditions for Newton solving. We employ the $L_2$-norm of the temperature fluctuations (with $\theta = \mathcal{T} - \mathcal{T}_0$) 
\begin{equation}
    \|\theta\|_2 = \left( \frac{1}{L_y}\frac{1} {L_z}\int_{-0.5}^{0.5}\int_{0}^{L_y} \int_{0}^{L_z} \theta^2(x, y, z)\, dxdydz \right)^{0.5},
\end{equation}
as an observable for plotting bifurcation diagrams throughout the paper. In addition, the thermal energy input $I$ due to buoyancy and the dissipation $D$ due to viscosity are used to plot phase portraits; see \S 2.3 of \citet{Reetz2020a} for detailed formulas. In order to visualize instantaneous flow fields or eigenvectors, we plot their temperature deviation fields $\theta$ on the $x$-$y$ plane at the midplane $z=0$.

\section{Results}
\label{sec:results}
\subsection{Spatio-temporal chaos in large domain simulations}
\label{sec:large_domain_DNS}
\begin{figure}
    \centering
    \captionsetup{font={footnotesize}}
    \captionsetup{width=13.5cm}
    \captionsetup{format=plain, justification=justified}
    \includegraphics[width=\columnwidth]{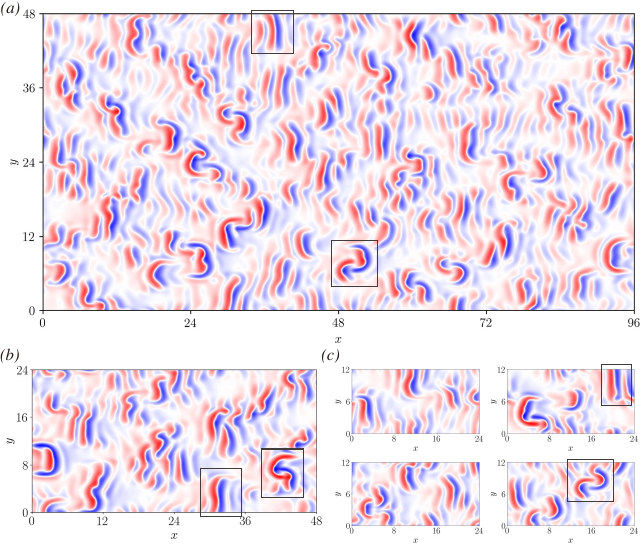}
    \caption{\label{large_DNS}Snapshots of midplane temperature field from DNS in domain $[L_x, L_y, L_z] = [96, 48, 1]$ (a), $[48, 24, 1]$ (b), and $[24, 12, 1]$ (c), at $(Ra,Pr, \gamma)=(11000, 1.07, 100\degree)$. The longitudinal burst pattern is captured in these three domains. Several rectangular boxes indicate locations where characteristic features of bursts are observed, to be compared with those in figures \ref{PO_small}(a)--(f). The same colour bar ($\theta$ range [-0.21,0.21]) is employed in all plots for direct comparisons.}
\end{figure}

\par We simulated the longitudinal burst pattern in several large spatial domains: $[L_x, L_y, L_z] = [96, 48, 1]$, $[48, 24, 1]$, and $[24, 12, 1]$. Instantaneous snapshots of the temperature field obtained from DNS are shown in figure \ref{large_DNS}. As can be seen, the background consists of modulated (wavy) transverse convection rolls, with low-amplitude temperature variations. A convection roll is made up of one red region, indicating hot rising fluid, and one blue region, indicating cold falling fluid; all temperature field snapshots depict the temperature deviation $\theta$ from the conductive flow. Rolls whose axes are along the direction of the flow, here $z$, are called longitudinal, while those whose axes are perpendicular to the main flow direction are called transverse; see figure \ref{ILC_figure}.

In the largest domain, the pattern characteristics observed in experiments \citep{Daniels2000} are clearly seen. The filamentary structures with high temperature span a non-negligible portion---approximately $20$-$30\%$---of the computational domain. We will sometimes refer to them as core bursting structures/patterns in the following and mark some of these coherent structures by rectangular boxes for convenience of comparison with later figures. These high-amplitude patches exhibit and self-organize into a preferred oblique orientation, and reflect the presence of long-wavelength motion. This oblique orientation is also present in the SDP pattern at slightly lower $Ra$ and was described in \citet{Zheng2026SDP}. This domain is large enough to observe all features of the emerging coherent thermal structures.

\par The domain in figure \ref{large_DNS}(b) is four times smaller than that in figure \ref{large_DNS}(a) and the same ratio holds from figure \ref{large_DNS}(b) to figure \ref{large_DNS}(c). In these two smaller domains, the oblique large-scale coherent features are less prevalent or even absent, but the core high-amplitude bursting structures with different phases are still present. The size of the domain in figure \ref{large_DNS}(c) is similar to that used in \citet{Reetz2020a, Reetz2020b, Zheng2026SDP} for investigating the SDP pattern. A common conclusion by these authors concerning the higher $Ra$ regime (such as here) is that the dynamics in this domain is characterized by many fast-slow, large- and small-scale competing modes and that it is non-trivial to observe or to construct recurrent motions from DNS data. The objective of this paper is to explore the bifurcation-theoretic origins of these complex convection patterns, with the specific goal of identifying invariant solutions including fixed points and periodic orbits underlying these observed structures. The strategy that we employ is to decrease again the domain size, or equivalently to impose discrete translation symmetries.

\subsection{Periodic orbit in a small domain}
\label{sec:POclosetohet}
\begin{figure}
    \centering
    \captionsetup{font={footnotesize}}
    \captionsetup{width=13.5cm}
    \captionsetup{format=plain, justification=justified}
    \includegraphics[width=\columnwidth]{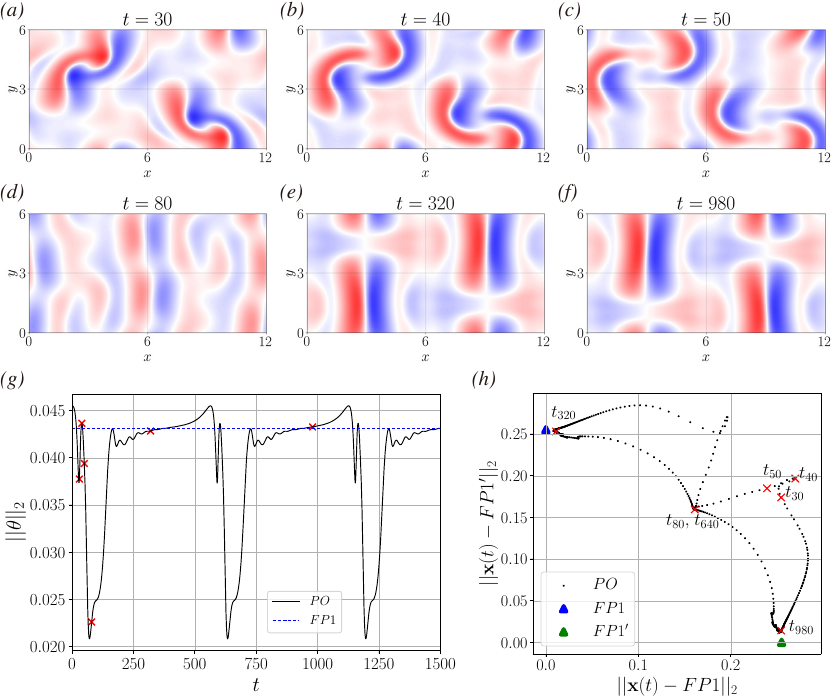}
    \caption{\label{PO_small}DNS in domain $[L_x, L_y, L_z] = [12, 6, 1]$ at $(Ra,Pr, \gamma)=(11000, 1.07, 100\degree)$. (a)--(f) Snapshots showing midplane temperature field ($\theta$ range [-0.21,0.21]) of the periodic orbit. The core structure of the bursting dynamics is captured by this periodic orbit of period $T=1125$. Snapshots (e) and (f) converge to two symmetrically-related equilibria (FP1 and FP1$^\prime$). (g) Time series of the periodic orbit where two plateaus are observed and correspond to the close approach to two equilibria. The temperature norm of FP1 (and FP1$^\prime$) is drawn as a horizontal dashed line. (h) Phase portrait: shown is the distance between each instantaneous flow field and two equilibria FP1 and FP1$^\prime$. The clustering of points is seen close to two equilibria. In (g) and (h), the six crosses mark the moments where snapshots (a)--(f) are taken.}
\end{figure}

\par By halving again the domain size in both spatially periodic directions, to $[L_x, L_y, L_z]=[12, 6, 1]$, a long temporally periodic orbit with period $T=1125$ is converged at $Ra=11000$ via Newton's method with four shots. The periodic orbit is weakly unstable in this domain and the initial condition is constructed from recurrent flow analysis. Snapshots from this periodic orbit are shown in figures \ref{PO_small}(a)--(f). All of the states in the periodic orbit have the spatial symmetry $S_\text{{PO}} \equiv \braket{\pi_{xz}\tau(0,L_y/2)} \sim Z_2$. This combination of rotation around the $y$ axis and translation in $y$ is most easily seen in figures \ref{PO_small}(e--f). Two intense rolls can be seen in figure \ref{PO_small}(f), and it is from this snapshot that we will begin our description. These two intense rolls become distorted, fragmented, and ramified (figures \ref{PO_small}a-b). At $t \approx 50$, the rolls pinch off and merge with neighbouring rolls at $t\approx 80$. The trajectory finally returns to another intense-roll state at $t=320$. The high-amplitude patches (or core bursting patterns) previously marked by rectangular boxes in figure \ref{large_DNS} and described in \S \ref{sec:large_domain_DNS} are correctly captured by the periodic orbit in figures \ref{PO_small}(a)--(f). Note that the dynamics of this periodic orbit is strikingly similar to the RPO7 shown in figure 12 of \citet{Zheng2025part3} for $Pr=0.71$ and $\gamma=90\degree$.

\par The states in figures \ref{PO_small}(e)--(f) converge to two symmetrically-related equilibria (which we will call FP1 and FP1$^\prime$) when used as initial conditions in Newton's method. Examining the time series and phase space projection in figures \ref{PO_small}(g)--(h), the dynamics indeed spends a long time close to these two equilibria, evidenced by two near-plateaus in the time series and by the clustering of points in the phase portrait. These observations suggest that this periodic orbit approaches a heteroclinic cycle between two symmetrically-related fixed points. For simplicity, in what follows we will not distinguish between our near-heteroclinic cycle and the heteroclinic cycle (of infinite period) which it approaches.

\par In figure \ref{PO_small}(h), one can notice that the dynamics slows down not only close to two equilibria but also around $t_{80}$ (and $t_{640}$). This suggests that the heteroclinic cycle possibly visits additional fixed points. However, at the lowest Rayleigh number ($Ra=10993.37$, thus longest period) that we have reached in our numerical continuation, we did not identify any new fixed point, and the corresponding time series such as figure \ref{PO_small}(g) does not contain other long-lived plateaus near $t_{80}$ (and $t_{640}$). A possible explanation for this mild slow-down is that the dynamics visits a ghost state of a saddle-node bifurcation of an equilibrium \citep{Zheng2025ghost}. Such a slow region has also been observed in another heteroclinic cycle discussed in \citet{Zheng2024part2}.

\begin{figure}
    \centering
    \captionsetup{font={footnotesize}}
    \captionsetup{width=13.5cm}
    \captionsetup{format=plain, justification=justified}
    \includegraphics[width=\columnwidth]{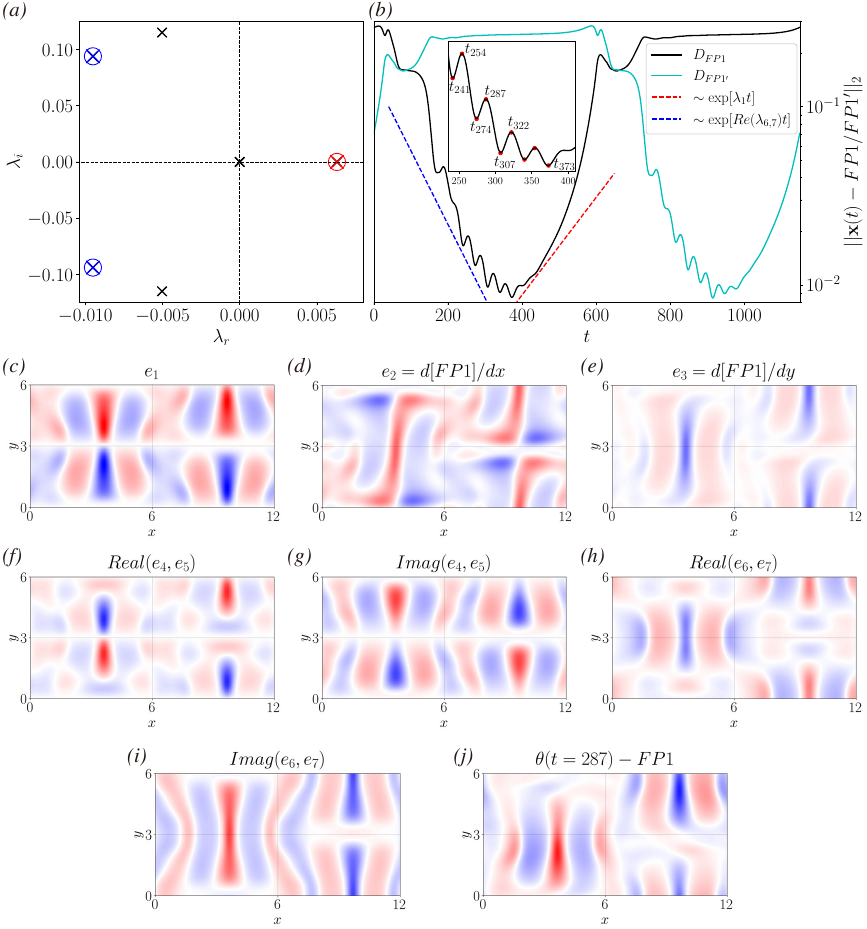}
    \caption{\label{hetero_emodes}(a) Seven leading eigenvalues of FP1 at $Ra=10993.37$: $[\lambda_{1}, \lambda_{2}, \lambda_{3}, \lambda_{4,5}, \lambda_{6,7}]=[0.0063, 0, 0, -0.005 \pm 0.115i, -0.0095 \pm 0.094i]$. Eigenvalue $\lambda_1$ (escaping, red) and $\lambda_{6,7}$ (approaching, blue) are marked in color. (b) $L_2$-distance between each instantaneous flow field of PO1 and FP1 (and FP1$^\prime$) at $Ra=10993.37$. The dynamics of PO1 is exponential (with oscillations of period $T\approx66$) for most of the cycle (black and cyan curves). The approaching (blue line) and escaping (red line) dynamics of PO1 with respect to FP1 are shown and are approximately governed by two eigenvalues of FP1. In the inset, the oscillating portion of the approaching dynamics is zoomed and important instants are marked. (c-i) Seven leading eigenmodes of FP1 at $Ra=10993.37$, visualized via the temperature field on the $x$-$y$ plane at $z=0$. Eigenmodes $e_{2,3}$ are neutral due to continuous translations in $x$ and $y$. Eigenmodes $e_{4,5}$ and $e_{6,7}$ are complex conjugate eigenpairs and so the visualizations shown in (f--i) are not unique choices of the representation of the two-dimensional eigenspace. (j) Subtraction of FP1 from $\theta(t=287)$,
    which resembles (i).}
\end{figure}

\begin{figure}
    \centering
    \captionsetup{font={footnotesize}}
    \captionsetup{width=13.5cm}
    \captionsetup{format=plain, justification=justified}
    \includegraphics[width=0.75\columnwidth]{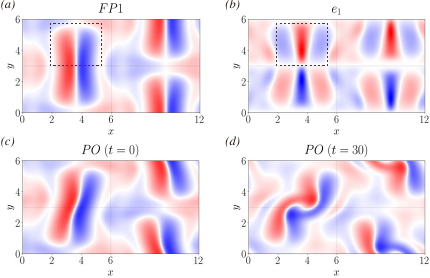}
    \caption{\label{FP1_2_bursting}From steady state FP1 to periodic orbit PO involving bursting at $Ra=11000$. (a) Converged FP1 with a phase different from figures \ref{PO_small}(e--f) and \ref{Bif_diagram}(h). (b) Unique unstable eigenmode $e_1$ of FP1 which is shown in figure \ref{hetero_emodes}(c). (c--d) Two instantaneous snapshots of PO, with (d) same as figure \ref{PO_small}(a) but with a different phase. The addition of $e_1$ to FP1 breaks the two reflection symmetries of FP1 and causes its intense rolls to rotate clockwise (left roll) and anti-clockwise (two right half-rolls), leading to the evolution of PO at $t=0$ in (c) and then to $t=30$ in (d).}
\end{figure}

\subsection{Analysis of the near-heteroclinic orbit}
\par Equilibrium FP1 has symmetries $S_\text{{FP1}} \equiv \braket{\pi_y, \pi_{xz}, \tau(L_x/2,L_y/2)} \sim D_2 \times Z_2$. Its spectrum of eigenvalues (in the full space) at $Ra=10993.37$ contains seven leading eigenvalues shown in figure \ref{hetero_emodes}(a): $[\lambda_{1}, \lambda_{2}, \lambda_{3}, \lambda_{4,5}, \lambda_{6,7}]=[0.0063, 0, 0, -0.005 \pm 0.115i, -0.0095 \pm 0.094i]$. Among these, $\lambda_{1}$ is real, $\lambda_{2,3}$ are neutral and correspond to the continuous translation symmetry in the two periodic directions, and $\lambda_{4,5}$ and $\lambda_{6,7}$ are complex conjugate pairs. A heteroclinic cycle approaches (and escapes from) an equilibrium along one of its stable (and unstable) manifolds. Since $\lambda_{1}$ is the only unstable eigenvalue, the cycle escapes from FP1 along this eigendirection. This is evidenced by figure \ref{hetero_emodes}(b), where the $L_2$-distance between each instantaneous flow field along the periodic orbit and FP1 (and FP1$^\prime$) are plotted. The red dashed line ($\sim$$e^{\lambda_{1}t}$) fits approximately the escape rate. We have also confirmed that escape is along $e_1$ by subtracting FP1 from the instantaneous flow fields in the escape regime; the resulting flow field is very close to $e_1$, shown in figure \ref{hetero_emodes}(c).

\par We believe that the addition of $e_1$ to FP1 that occurs as PO leaves FP1 is responsible for the core bursting phenomenon. We argue for this in figure \ref{FP1_2_bursting}, which shows again FP1, $e_1$, and two instantaneous snapshots of PO, all with consistent phase. Eigenmode $e_1$ is antisymmetric in both $\pi_y$ and $\pi_{xz}$ whereas FP1 has both $\pi_y$ and $\pi_{xz}$ symmetries; when $e_1$ is added to FP1, the two reflection symmetries of FP1 are broken. We first focus on the left upper half intense roll of figure \ref{FP1_2_bursting}(a), as indicated by the dashed rectangular box; an analogous dashed-line box is placed at the same location in figure \ref{FP1_2_bursting}(b). When $e_1$ is added to FP1, the red (blue) part of FP1 is weakened (strengthened) by the weak blue part of $e_1$, in the left and right part of the dashed-line box, respectively. In addition, the central red part of $e_1$ (at $x\approx3.8$) has the effect of moving the boundary between red and blue in the dashed-line box to the right. The situation in the lower half intense roll is the opposite: the red (blue) part of FP1 is strengthened (weakened) by the weak red part of $e_1$, with the central blue part of $e_1$ reinforcing (suppressing) the blue (red) portion at $x\gtrsim 3.8$ ($x\lesssim 3.8)$, thus moving the red-blue boundary towards the left. The eigenmode thus introduces a clockwise rotation. This rotation can be seen in figure \ref{FP1_2_bursting}(c--d). The analysis for the two half intense rolls on the right part of figure \ref{FP1_2_bursting}(a) is similar: the upper half-roll tends to rotate towards the right as its blue part is strengthened, while the lower half-roll tends to rotate towards the left as its red part is strengthened.

\par We return to the discussion of the remainder of PO, namely its behaviour as it approaches FP1. Unlike the escaping phase, the approaching phase shown in figure \ref{hetero_emodes}(b) and its inset is oscillatory. Indeed, the leading stable eigenvalues of FP1 are all complex conjugate pairs, whose imaginary part is close to the oscillation frequency. By measuring the period of oscillation, we determined that $\omega=2\pi/T\approx 6.28/66=0.095$, corresponding precisely to $\lambda^i_{6,7}$. Not surprisingly, the real part of $\lambda_{6,7}$ also captures well the approaching rate as shown by the blue dashed line in figure \ref{hetero_emodes}(b). A similar oscillatory approach to (and departure from) saddles of (near-)heteroclinic orbits has been reported in \citet{bengana2019spirals}. The eigenmodes $e_{6,7}$ associated with $\lambda_{6,7}$ are shown in figures \ref{hetero_emodes}(h--i); they are symmetric in $\pi_y$, antisymmetric in $\pi_{xz}$, and have the symmetry $\braket{\pi_{xz}\tau(0,L_y/2)}$ as $S_\text{{PO}}$. Figure \ref{hetero_emodes}(j) shows that the difference between the heteroclinic orbit and FP1 greatly resembles the imaginary part of eigenvectors $e_{6,7}$ at the instant $t=287$. (The oscillatory behaviour of the approach and the two-dimensionality of the eigenspace imply that this resemblance holds only at selected instants.) Note that the periodic orbit does not approach FP1 along the leading stable (least negative) eigendirections $e_{4,5}$, as would be usual for a heteroclinic orbit. This is because the periodic orbit exists in the symmetry subspace $\braket{\pi_{xz}\tau(0,L_y/2)}$, to which $e_{6,7}$ also belongs. In contrast, eigenmodes $e_{4,5}$ shown in figure \ref{hetero_emodes}(f--g) have different symmetries $\braket{\tau(L_x/2,L_y/2)}$.

\subsection{Bifurcation structure}
\begin{figure}
    \centering
    \captionsetup{font={footnotesize}}
    \captionsetup{width=13.5cm}
    \captionsetup{format=plain, justification=justified}
    \includegraphics[width=\columnwidth]{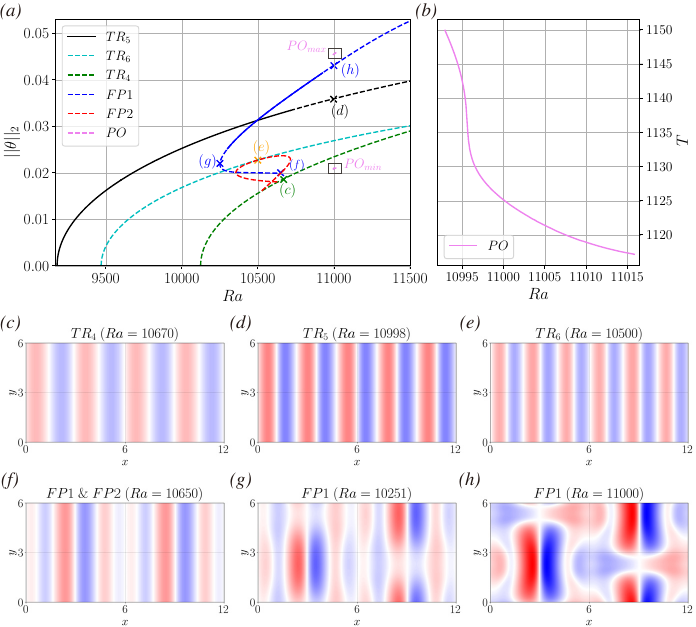}
    \caption{\label{Bif_diagram}(a) Bifurcation diagram of five equilibria and one periodic orbit. Equilibrium TR$_5$ (five rolls) bifurcates from the stable laminar base flow at $Ra=9180$, TR$_4$ (four rolls) and TR$_6$ (six rolls) bifurcate from the unstable laminar base flow at $Ra=10124$ and $Ra=9470$, respectively, all in circle pitchfork bifurcations. State FP2 connects TR$_4$ and TR$_6$ states via pitchfork, saddle-node and transcritical bifurcations; FP1 bifurcates from FP2 in a pitchfork bifurcation. Orbit PO bifurcates from FP1 in a global heteroclinic bifurcation and its period tends to diverge close to the global bifurcation point, shown in (b). (c)--(h) Temperature field of equilibria on the $z=0$ midplane, with $\theta$ range [-0.16,0.16]. The six equilibria depicted in (c)--(h) are indicated by crosses on the bifurcation diagram of (a).}
\end{figure}

We now wish to explore the bifurcation-theoretic origin of PO and FP1 from the conductive base state by situating them within a bifurcation diagram. Figure \ref{Bif_diagram}(a) shows the various branches of equilibria that we have computed, and includes the long periodic orbit PO, which is represented via its maximum and minimum values of $\|\theta\|_2$. The parametric continuation of PO in Rayleigh number is numerically challenging (even with more than four shots) and time-consuming, and so we have only been able to continue this periodic orbit forward and backward until $Ra=11016$ and $10993.37$. The (very) small range in Rayleigh number over which we have computed PO is more visible in figure \ref{Bif_diagram}(b), which displays the evolution of the period over this small range. The period of PO increases monotonically as the Rayleigh number decreases and would eventually diverge at the global bifurcation point (which we will not discuss further). \citet{Daniels2000} suggest that both the density and the frequency of the bursts increase as the Rayleigh number is increased, and the bursts eventually develop into a turbulent state. Like us, these authors observe a decrease in period with increasing $Ra$. 

\par The bifurcation diagram of figure \ref{Bif_diagram}(a) shows five branches of steady states; representative flows from each are shown in figure \ref{Bif_diagram}(c--h). The branch FP1 contains the state that we believe to undergo a global bifurcation terminating the periodic orbit PO, as described in \S \ref{sec:POclosetohet}. Indeed, figures \ref{PO_small}(e--f) show states belonging to PO that resemble two symmetrically related versions of FP1 at $Ra=11000$, shown in figure \ref{Bif_diagram}(h). Additional support for the relationship between FP1 and PO is given by the fact that the temperature norm $\|\theta\|_2$ of FP1 at around $Ra=11000$ is close to that of PO$_{\rm max}$, as is also seen in the time series in figure \ref{PO_small}(g). 

Two branches of FP1 states are created at a saddle-node bifurcation at $Ra=10251$, at which the flow is shown in figure \ref{Bif_diagram}(g). The upper branch contains the FP1 state which is visited by the PO. It is linearly stable between two pitchfork bifurcations that occur at $Ra=10291.4$, near the saddle-node bifurcation, and at $Ra=10924.7$, near which the flow is shown in figure \ref{Bif_diagram}(h), almost identical to figure \ref{PO_small}(e). The lower FP1 branch is linearly unstable. Traversing these FP1 branches starting from figure \ref{Bif_diagram}(h), the two intense rolls weaken and the wide diffuse patches become long and narrow, leading to the distorted rolls of figure \ref{Bif_diagram}(g), and culminating in the straight convection rolls seen in figure \ref{Bif_diagram}(f), which are uniform along the $y$-direction but vary in intensity along the $x$-direction. The state in figure \ref{Bif_diagram}(f) also belongs to FP2, a branch of $y$-independent states on which branch FP1 terminates via a circle pitchfork bifurcation. States along branch FP2 have symmetries $S_\text{{FP2}} \equiv \braket{\pi_y, \tau(0, \Delta y), \pi_{xz}, \tau(L_x/2, 0)} \sim [O(2)]_y \times [D_2]_{xz}$ and the circle pitchfork bifurcation breaks the $[O(2)]_y$ symmetry, leading to $S_\text{{FP1}} \equiv \braket{\pi_y, \pi_{xz}, \tau(L_x/2,L_y/2)} \sim D_2 \times Z_2$.

Understanding the origin of FP2 requires describing the remaining branches of figure \ref{Bif_diagram}(a). Three branches, TR$_4$, TR$_5$, and TR$_6$ containing four, five, and six identical transverse co-rotating rolls, bifurcate from the conductive state; their representative flows are shown in figures \ref{Bif_diagram}(c--e). State TR$_5$, the first branch to bifurcate, is linearly stable until $Ra=10700$; TR$_4$ and TR$_6$ are linearly unstable at all $Ra$. These have symmetry groups $S_{TR_n} \equiv \braket{\pi_y, \tau(0, \Delta y), \pi_{xz}, \tau(L_x/n, 0)} \sim [O(2)]_y \times [D_n]_{xz}$, with $n=4, 5, 6$. The FP2 branch bifurcates from two TR$_4$ states with different phases at $Ra=10527$ and $Ra=10630$ in two pitchfork bifurcations. The FP2 branch intersects TR$_6$ in a transcritical bifurcation at $Ra=10500$. The FP2 branch is thus a connector branch connecting four- and six-straight-roll states. Along this connector branch, we observe both roll-merging (or roll-splitting) and roll-disappearing (or roll-creation) phenomena, as reported in \citet{Zheng2024part1}. We present a detailed analysis of this scenario, particularly its correspondence with the $D_2$--$D_3$ mode interaction normal form equations in a companion paper \citet{Zheng2026mode}, to which we refer interested readers.

\section{Statistical description of spatio-temporal chaos based on a single periodic orbit}
\label{sec:statistics}
\begin{figure}
    \centering
    \captionsetup{font={footnotesize}}
    \captionsetup{width=13.5cm}
    \captionsetup{format=plain, justification=justified}
    \includegraphics[width=\columnwidth]{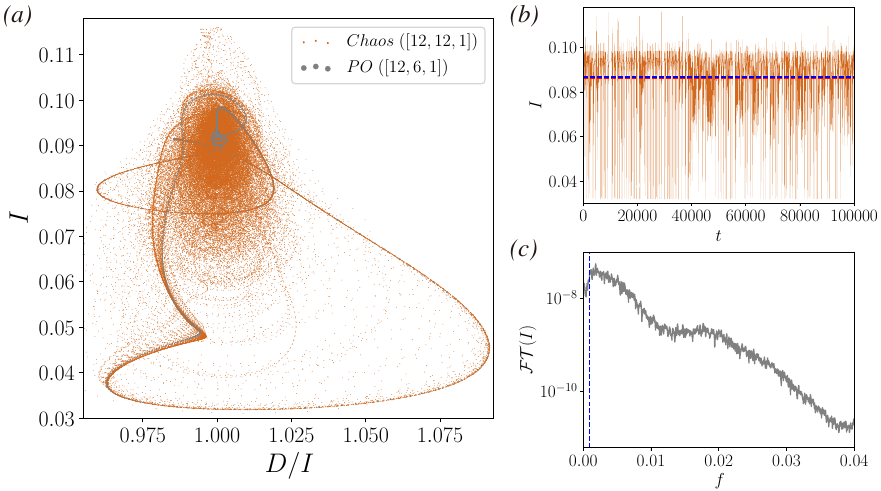}
    \caption{\label{DI_projection}Projection and statistics at $(Ra,Pr, \gamma)=(11000, 1.07, 100\degree)$. (a) Two-dimensional phase space projection of the instantaneous flow fields, separated by $\Delta t=1$, of the chaotic dynamics in domain $[12,12,1]$ and of the converged periodic orbit in domain $[12,6,1]$ with period $T=1125$, onto the thermal energy input ($I$) and the viscous dissipation over energy input ($D/I$). The simulation starts from random initial conditions and lasts $10^5$ time units. (b) Time series of the same data in (a). The averaged energy input ($I$) of the chaotic dynamics and of the periodic orbit are shown as red and blue dashed horizontal lines, respectively. (c) Smoothed Fourier spectrum of the time series in (b). The spectrum peaks at approximately the inverse period ($f_p=1/1125$) of the periodic orbit (blue).}
\end{figure}

\par Comparing snapshots of large-domain simulations in figure \ref{large_DNS} and the periodic orbit that we converged in the smallest domain $[12,6,1]$ in figure \ref{PO_small}(a--f), it can be noticed that different instants of the periodic orbit in the smallest domain correspond approximately to different spatial locations of one instant of a large-domain simulation. In other words, the chaotic dynamics in large domains contains many different phases of the converged periodic orbit, particularly in terms of the core bursting structure. Similar observations have been reported in chapter 6 of \citet{Reetz2019thesis} describing the crawling rolls pattern, simulated at very different control parameters $(Ra,Pr,\gamma)=(3350, 1.07, 40\degree)$, and in a smaller computational domain. \citet{Reetz2019thesis} found one periodic orbit that almost perfectly captured the crawling rolls pattern and this periodic orbit was also shown to predict very well the flow statistics. The discovery of one important periodic orbit that is able to predict the statistics of transitional turbulence was first reported and discussed by \citet{Kawahara2001} in a constrained plane Couette flow. In this work, we also seek to use the periodic orbit that we identified in the smallest domain to quantitatively describe the chaotic dynamics observed in a larger domain.

\par For a quantitative comparison, we show in figure \ref{DI_projection}(a) a phase portrait (spanned by energy input $I$ and dissipation $D$) of the converged periodic orbit in domain $[12,6,1]$ and of the DNS from random initial conditions in domain $[12,12,1]$. The reason for doubling the domain size is to accommodate two complete intense rolls in the spanwise direction $y$. Although other more complex (large-scale) dynamics---mode interactions---may set in, we expect the bursting cycle to be observable and be the dominant dynamics. We have confirmed that doubling the streamwise dimension (thus fitting four intense rolls in $x$) gave similar results. Based on the phase space projection, we observe that the long periodic orbit is surrounded by the chaotic trajectory. As expected, in this doubled domain, the dynamics is still quite constrained and displays approximately the behaviour of heteroclinic cycles. Since this periodic orbit spends a long time close to two symmetrically-related equilibria, it is not surprising to see the clustering of points close to these two equilibria in the doubled domain ($D=I\approx0.091$). Moreover, the clustering of points at $D\approx I\approx0.048$ suggests again that the dynamics (in the doubled domain) slows down and potentially visits the ghost of a saddle-node bifurcation of an unknown equilibrium \citep{Zheng2025ghost}.

\par Figure \ref{DI_projection}(b) shows a time series representing the same data set (energy input) as in figure \ref{DI_projection}(a). The mean of the chaotic dynamics and of the periodic orbit are calculated and marked as dashed lines; the difference between these two means is so small as to be barely visible. Furthermore, many other averaged quantities such as temperature and velocity norms ($\|\theta\|_2$, $\|\boldsymbol u\|_2$) of the periodic orbit in domain $[12,6,1]$ all give excellent estimates of the statistics of chaos in the spanwise-doubled domain. The Fourier spectrum of the energy input series is shown in figure \ref{DI_projection}(c); the spectrum has been smoothed via a Savitzky-Golay filter with a window size of 100 adjacent data points and third-order polynomial fitting using least squares. The most dominant frequency is very close to the inverse period of the periodic orbit, shown as the blue vertical line. Taken together, these results support the idea that the statistics of chaotic dynamics are centred around the unstable periodic orbit.

\par Note, however, that by further increasing (doubling) the domain size, or in a spatially extended (weakly) turbulent flow as in figure \ref{large_DNS}(a), the statistics of the chaotic DNS and of the periodic orbit might not match as well as those illustrated in figure \ref{DI_projection}. This might be expected, since other (unknown) dynamically relevant periodic orbits capturing other aspects of the dynamics may set in and become dominant; consequently, the periodic orbit that we converged may become less important to the dynamics. This is also understandable from a theoretical point of view based on periodic orbit theory \citep{cvitanovic1991periodic, Cvitanovic1991}; the statistical weight of our periodic orbit decreases (in larger domains) due to its linear instability.

\section{Discussion, conclusions, and outlook}
\label{sec:conclusion}
\par In this work, we have studied the spatial and temporal dynamics of the longitudinal burst pattern in a specific parameter regime of inclined thermal convection, a fully 3D Navier--Stokes configuration. This canonical fluid mechanical system and particularly its shear-dominant regime are adopted, because of its closeness (in terms of the amount of laminar shear) to a pure shear flow as well as its relative simplicity (compared to a pure shear flow) thanks to the linear instability taking the form of transverse convection rolls. 

\par We start our investigations in large spatial domains capturing all complex features of the pattern. By successively decreasing the computational domain size, we reduce the phase space---thus the dimension and complexity of the dynamical system---to a minimum flow unit sustaining the core bursting dynamics. Although certain aspects of the pattern are lost in smaller boxes (for instance, the large scale oblique features of the pattern, as indicated by ``within diamond panes'' in the pattern name), the main pattern features remain present and observable. We then converged a long periodic orbit underlying the bursts.

\par Our analysis suggests that the long periodic orbit PO is created by a global bifurcation in the minimum flow unit, as has been found for the periodic orbits---PO4 and PO5 in \citet{Zheng2026SDP}---capturing switching diamond panes patterns at lower Rayleigh numbers. The bifurcation-theoretic origin of PO is established. The bifurcation diagram in figure \ref{Bif_diagram}(a) establishes possible connections between branches of invariant solutions in our configuration: laminar base flow $\rightarrow$ straight convection rolls TR$_4$ and TR$_6$ $\rightarrow$ connector FP2 $\rightarrow$ FP1 containing intense rolls $\rightarrow$ near-heteroclinic orbit PO containing bursting rolls. We suggest that the unique unstable eigenvector of FP1 is responsible for creating the core bursting structures.

\par In addition to the bifurcation analysis, we report that in the small flow units ($[12,6,1]$ and $[12,12,1]$), the statistics of the near-heteroclinic orbit reflect very well those of the chaotic flow, and thus this periodic orbit can enable a quantitative description based on periodic orbit theory \citep{cvitanovic1991periodic, Cvitanovic1991}. Clarification of the nature of transitional turbulence via invariant solutions and periodic orbit theory has been a tantalizing goal for a long time. Many invariant solutions have been computed for a variety of flows and parameter regimes, but a comprehensive enumeration of solutions up to a given level of stability is lacking \citep{Cvitanovic2013}. To the best of our knowledge, the most exhaustive attempt in this direction includes \citet{Chandler2013, Page2024, Golden2026} for two-dimensional Kolmogorov flow and \citet{Zheng2025part3} for three-dimensional thermal convection.

\par Overall, our investigation of this intriguing pattern has provided new insights into the complex pattern formation in fluid convection in an inclined layer. Through a combination of numerical simulations and bifurcation analysis, we have identified invariant solutions associated with the bursting dynamics in this particular parameter regime and studied their bifurcation structures. As a future research direction, the mechanism for the loss of spatial localization (when increasing the inclination angle) compared to localized longitudinal bursts at lower inclination angles ($\gamma \approx 80\degree$) could be explored. The question of the fundamental understanding of the large scale oblique orientations of pattern is also open, and this concern was already raised and partially discussed in \citet{Zheng2026SDP}.

\backsection[Acknowledgements]{The authors wish to acknowledge F. Reetz and O. Ashtari for comments, suggestions, and fruitful discussions.}
\backsection[Funding]{This work was supported by the European Research Council (ERC) under the European Union's Horizon 2020 research and innovation programme (grant no. 865677).}
\backsection[Declaration of interests]{The authors report no conflict of interest.}

\bibliographystyle{jfm}

\end{document}